\documentclass[preprint,11pt,number,sort&compress]{elsarticle}
\usepackage[a4paper,left=25mm,right=25mm,top=24mm,bottom=25mm]{geometry}
\usepackage{amsmath,amssymb,booktabs,graphicx,microtype,xcolor,placeins}
\usepackage[font=small,labelfont=bf]{caption}
\definecolor{ink}{HTML}{174969}
\usepackage[colorlinks=true,allcolors=ink]{hyperref}

\makeatletter
\def\ps@pprintTitle{\let\@oddhead\@empty\let\@evenhead\@empty\def\@oddfoot{\small\itshape Research manuscript\hfill\thepage}\let\@evenfoot\@oddfoot}
\makeatother
\newcommand{\fig}[2]{\begin{figure}[htbp]\centering\includegraphics[width=\linewidth]{figures/#1.pdf}\caption{#2}\label{fig:#1}\end{figure}}
\newcommand{\T}{^{\mathsf T}}

\hypersetup{pdfauthor={Qineng Wang, Xiangyun Qiao, Huiyuan Wang, Xiangcheng Sun, Hairun Xie}}
\begin{document}
\begin{frontmatter}
\title{Radiative thermal equilibrium of a kilometre-long antenna truss by finite-strip prediction and full-array correction}
\author[lab]{Qineng Wang}
\author[lab]{Xiangyun Qiao}
\author[lab]{Huiyuan Wang}
\author[lab]{Xiangcheng Sun}
\author[lab]{Hairun Xie\corref{cor}}
\cortext[cor]{Corresponding author: xiehr@microsate.com}
\address[lab]{Key Laboratory for Satellite Digitalization Technology, Innovation Academy for Microsatellites, Chinese Academy of Sciences, Shanghai, China}
\begin{abstract}
Repeated bays in an antenna truss can have nearly identical temperatures while exchanging heat with distant members. We exploit this difference to reduce the cost of repeated full-array nonlinear updates in a 625-bay thermal model. A finite strip supplies both ends and a central temperature field. We extend that field, recompute irradiation over the full array and test nodal and global heat balance. A rejected field supplies the residual for one full-array correction. If the corrected field still fails, we lengthen the strip. For two isolated exposures with preloaded optics, an 80-bay strip selected retrospectively reduced online time by 63.5--79.9\% relative to full-array iteration. Changing the diffuse sample raised the first passing length to as many as 320 bays. In two replays of one three-step trajectory under nearly axial collimated illumination, correction with fallback saved 23.4--26.2\% relative to continuing the full-array solution. A finite solar disk exposed a failure mode. At $89.55^\circ$ elevation the computed end disturbance reached 152 bays at a 0.01~K threshold. Starting with 160 bays and retrying at 320 cost more than solving the full array directly. A shared-optics CalculiX comparison through 80 bays gave a maximum nodal difference below 0.65~mK at a common global tolerance. Kilometre-scale comparisons test the same discrete equations. Optical sensitivity exceeds the solver differences.
\end{abstract}
\end{frontmatter}
\section{Introduction}
Solving an antenna truss with hundreds of identical bays requires a choice about where to spend the nonlinear iterations. The central bays may have nearly the same temperature. At the ends, missing neighbours alter both direct sunlight and thermal irradiation. Even at the centre, a weak contribution from a distant member can upset local heat balance. How much of the truss must be solved repeatedly if every bay must still satisfy the finite-array equations?

\fig{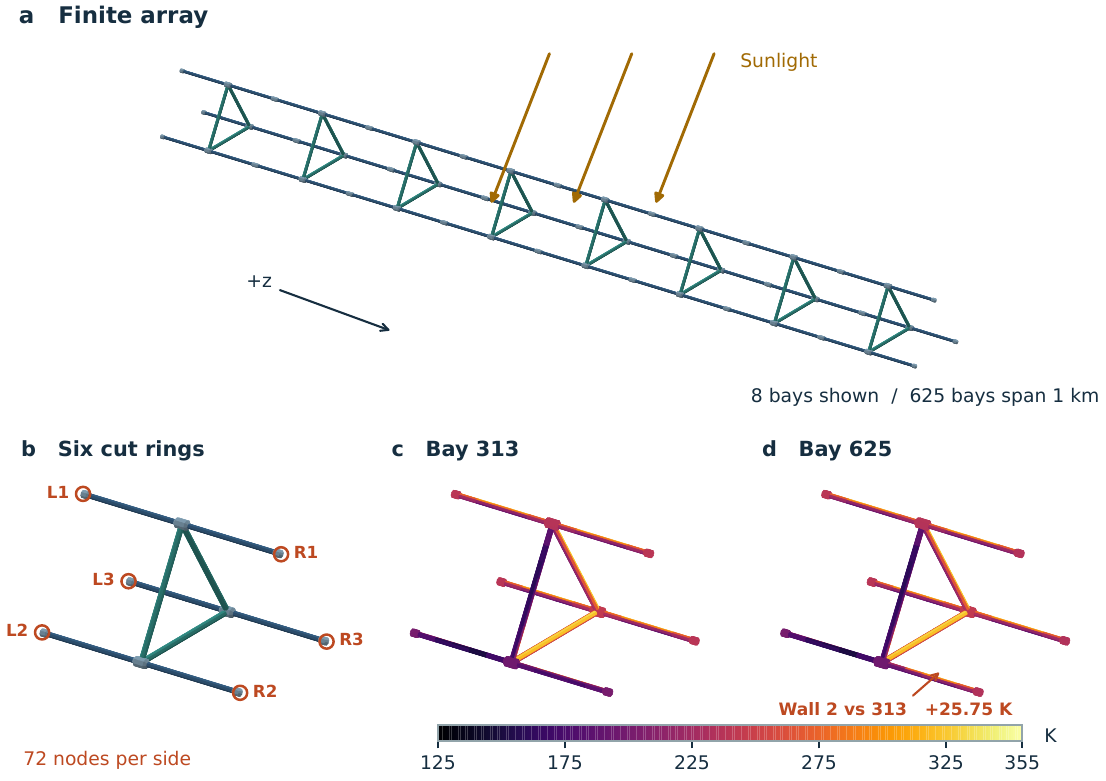}{The finite structure and the thermal unknowns. (a) Eight successive bays under one illustrative beam direction. (b) Three longitudinal tubes cross each side of a bay. Each marked ring has 24 nodes. The transverse members form a single triangular frame. (c,d) Colours show mean exterior face temperatures in case O. The arrow marks the right segment of chord 2. Its underlying wall mean is 25.75~K higher in bay 625 than in bay 313. Retaining this end while repeating the centre motivates the strip calculation.}

Thermal distortion of antenna-support trusses has long been studied in orbit-specific settings \cite{distort}. Recent work couples thermal and dynamic responses in a space environment \cite{truss}. Structural design also has to accommodate electromagnetic performance \cite{design} and dynamic constraints \cite{dynamic}. For preliminary thermal design, a repeated structure poses two separate questions. Can the local field be reconstructed at low cost for a new direction? Can the result be trusted over the full span, where a small systematic temperature difference accumulates along the chords? Figure~\ref{fig:geometry} illustrates why a single periodically repeated temperature is an incomplete answer.

Component methods offer a starting point. Static condensation permits the elimination of interior unknowns before interface assembly \cite{rb}. Port reduction further compresses the interface space \cite{port,optimal}, with dedicated techniques for certification \cite{cert}. Nonlinear component models can reduce evaluation costs through hyperreduction \cite{hyper} or use domain-decomposed residual minimization \cite{dd}. We retain the complete ring space. The repeated operation here is a thermal tangent factorization, and all interior temperatures enter the nonlinear heat balance. Radiation requires its own treatment. Hierarchical radiosity methods address the cost of radiative exchange \cite{rad}. Our reduction instead acts on the length over which repeated nonlinear corrections are performed.

The distinction matters for a test of physical locality. A nearly periodic temperature field could coexist with appreciable radiative exchange between distant parts. We therefore perform two different experiments. In one, only the candidate temperature field comes from a shorter strip. In the other, we remove distant radiative interactions and solve the modified problem. We evaluate both fields with the original finite-array equations. Multifidelity methods exploit differences in evaluation cost \cite{multifidelity}. Here we measure the additional expense of building a ten-bay library and ask how many queries would recover it once short strips are already available.

Our approach uses the full-array balance check twice. It determines whether to accept the extension and supplies the right-hand side for a correction if the extension fails. A second check decides whether a longer strip is needed. For example, at $89.55^\circ$ elevation one correction recovered a rejected 160-bay field in 3.66~s of additional work. At $89.60^\circ$ the same operation failed. We examine the choice between correcting and enlarging a strip, compare both with continuing a previous full-array solution, and test how the choice depends on the optical discretization. The longest independently assembled CalculiX chain spans 128~m. At 1~km we compare solution strategies for the same solid model.

\section{Thermal model}
\subsection{Repeated solid geometry}
Let $N$ denote the number of bays with pitch $p=1.6$~m along $z$. Three chord axes lie on an equilateral triangle of side 0.935~m. Their polar angles in the transverse plane are $90^\circ$, $210^\circ$ and $330^\circ$. A bay extends between hinge midplanes. Each chord contains two 687~mm composite tubes, a 114~mm central aluminium seat and two 56~mm half hinges. Three 865~mm composite members join the seats at midspan. The chord and transverse tubes have outer radii of 14 and 16~mm, respectively, and wall thickness 1~mm. The aluminium profile reaches radii of 24~mm at a hinge and 32~mm at a seat.

Eight sectors around each tube and two radial layers represent the wall and an equivalent 1.5~mm blanket on composite members. Both layers are aluminium over the fittings. Five axial elements span each straight chord segment and eight span a transverse member. The mesh has 1,248 eight-node bricks (C3D8), 2,016 nodes and 624 exterior quadrilaterals per bay. We tie each transverse wall end to the two nearest seat pads by assigning each of its 16 nodes to its nearer pad. Blanket ends remain free. Each cross section shares 72 temperatures with the adjacent bay, without a contact jump. Exposed end cuts and internal faces have zero prescribed flux. Only the selected exterior quadrilaterals radiate.

The thermal conductivities of the composite, aluminium and equivalent blanket are respectively 8, 155 and 0.002~W\,m$^{-1}$K$^{-1}$. These isotropic values define the numerical experiment. Exterior aluminium has shortwave absorptance 0.32 and longwave emissivity 0.80. The corresponding blanket properties are $\alpha=0.14$ or 0.50 and $\epsilon=0.69$. The model omits active heating, planetary fluxes, thermal storage, compliant joints and mechanical feedback. Each case represents a separate steady exposure.

\subsection{Finite visibility and diffuse exchange}
Azimuth $a$ and elevation $e$ define the unit direction towards the Sun,
\begin{equation}
 d=(\cos a\cos e,\ \sin a\cos e,\ \sin e)\T .
\end{equation}
For a face $f$ of area $A_f$ and outward normal $n_f$, the incident direct flux is $s_f=1361\,v_f\max(0,n_f\cdot d)$ in W\,m$^{-2}$. We compute the visible fraction $v_f$ by weighted ray tests at four face quadrature points. A first hit outside the finite array leaves the point illuminated. All members see the same incident vector before occlusion.

For diffuse exchange, let $F$ map outgoing flux to incident flux. A block $F_k$ couples a bay to a source $k$ pitches away. We trace cosine-weighted rays from random surface points with Embree and combine opposing estimates of exchanged area before division by the receiving area. Thus $A_f F_{fg}=A_g F_{gf}$. We check that each row sum is below one. Rays that miss the structure escape to space. Translation of a first-hit offset is valid because a ray crossing either end plane away from this straight chain cannot return. Blocks are applied only to available source and receiver pairs. The base sample uses 2,048 rays per face, seed 43, with offsets searched through 624 bays in each direction. A second sample uses 8,192 rays and seed 73.

Write $D_\alpha,D_\epsilon$ for diagonal face properties including the aluminium values. Define a scattering solve $\mathcal S_\rho(b)$ by iterating $h^{j+1}=b+F D_\rho h^j$ from $h^0=b$ until the largest flux change is below $10^{-9}$~W\,m$^{-2}$. The absorbed fluxes are
\begin{align}
 q_s &= D_\alpha\,\mathcal S_{1-\alpha}(s),\\
 q_i(T)&=D_\epsilon\,\mathcal S_{1-\epsilon}(F E(T)),\\
 E_f(T)&=\frac{\epsilon_f\sigma}{A_f}\sum_g w_{fg}
       \left[(H_{fg}T)^4-T_0^4\right].
\end{align}
Here $g$ indexes the four Gauss points, $H_{fg}$ interpolates their temperatures, $w_{fg}$ includes the surface Jacobian, $T_0=3$~K and $\sigma=5.670374419\times10^{-8}$~W\,m$^{-2}$K$^{-4}$. We use net emission relative to space consistently in the exchange and exterior loss terms.

\subsection{Two balance tests}
For each bay the conductive matrix $K$ follows from full $2^3$ Gauss integration. Its local residual is
\begin{equation}\label{eq:res}
 r=KT+\sum_{f,g}H_{fg}\T w_{fg}
 \left\{\epsilon_f\sigma[(H_{fg}T)^4-T_0^4]-q_{s,f}-q_{i,f}(T)\right\}.
\end{equation}
We sum tied entries at their masters and add both contributions at every shared section. Let $R$ be the resulting assembled residual and $P_s=\sum_f A_f q_{s,f}$ the total absorbed shortwave power including reflections. Our acceptance conditions are
\begin{equation}\label{eq:gate}
 r_\infty=\|R\|_\infty<10^{-6}\ {\rm W},\qquad
 \eta=\frac{|\sum_f A_f(E_f-q_{s,f}-q_{i,f})|}{P_s}<10^{-6}.
\end{equation}
The numerator before taking the absolute value equals $\mathbf{1}\T R$ to assembly precision. A local imbalance can cancel elsewhere or be diluted by the total power. We additionally record $\|R\|_1/P_s$ to diagnose cancellation. These tests measure discrete heat balance. A temperature error bound would also require stability information about the nonlinear operator.

\section{Finite-strip solution and extension}
\fig{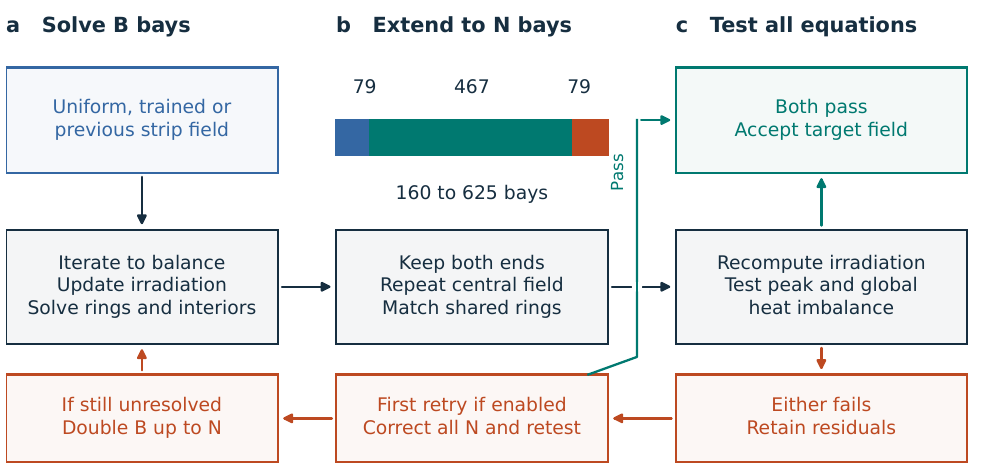}{Prediction and recovery for a target of $N$ bays. The example uses $B=160$ and $N=625$. A failed check can supply one correction on all $N$ bays. The doubling control skips this correction. Both routes retain the full-array balance tests.}
\subsection{Coupled ring corrections}
We first describe the solver common to a strip and a fully expanded chain. At each step we reevaluate Eq.~\eqref{eq:res} on all current bays. For the ordinary exposures a central bay supplies the tangent
\begin{equation}
 H=K+\sum_{f,g} H_{fg}\T 4\epsilon_f\sigma w_{fg}
 (H_{fg} T_{\rm mid})^3 H_{fg}.
\end{equation}
The choice omits the derivative of incoming irradiation. Neighbours still influence every residual evaluation. After applying the pad constraints, partition $H$ into ring indices $p$ (both faces) and interior indices $i$. Define
\begin{align}
 L&=H_{ii}^{-1}H_{ip}, & S&=H_{pp}-H_{pi}L,\\
 b_j&=r_{p,j}-L\T r_{i,j},&
 \delta T_{i,j}&=H_{ii}^{-1}r_{i,j}-L\delta T_{p,j}.
\end{align}
Symmetry permits the transpose in $b_j$. If $P_j$ extracts the two rings of bay $j$, the section correction $u$ solves
\begin{equation}\label{eq:schur}
 \left(\sum_{j=1}^B P_j\T S P_j\right)u=\sum_{j=1}^B P_j\T b_j,\qquad
 \delta T_{p,j}=P_j u .
\end{equation}
We factor the interior once per step, solve the block tridiagonal section system, recover all interiors and set $T\leftarrow T-\lambda\delta T$. The first update uses $\lambda=1$. Later updates use $1/2$ if the peak imbalance exceeds 70\% of its preceding value and unity otherwise. The ordinary solver rejects a nonpositive temperature and limits the iteration to 40 residual evaluations.

With fixed bay resolution and sampled offset set, both the repeated block operations and the section solve scale linearly in $B$ for fixed iteration counts. A longer sampled reach or more scattering iterations raises the work. At $B=625$ the assembled mesh contains 780,000 elements and 1,215,072 distinct nodes. Eliminating 96 dependent temperatures per bay leaves 1,155,072 thermal unknowns. The ring system contains $72(B+1)=45,072$ unknowns. All interiors are recovered for the next heat balance.

\subsection{Initialization with and without a previous field}
The uniform start is $[P_s/(B\sigma\sum_{f\in{\rm bay}}A_f\epsilon_f)]^{1/4}$. For the trained start, each library entry contains the entire temperature field $X_l$ of a ten-bay CalculiX chain. Only cases with the requested blanket absorptance participate. For angular coordinates $(a,e)$ in degrees we compute
\begin{equation}
 \widehat X=\frac{\sum_l w_l X_l}{\sum_l w_l},\qquad
 w_l=\exp\left[-\frac12\left(\frac{(a-a_l)^2}{h_a^2}
 +\frac{(e-e_l)^2}{h_e^2}\right)\right].
\end{equation}
We scale by the largest weight and discard scaled weights no larger than $10^{-12}$. The first and last four bays supply the ends, using at most $\lfloor B/2\rfloor$ per side. The mean of bays 5 and 6 fills the interior. Shared temperatures are averaged. This initialization encodes end environments observed in the library. Incident infrared flux during the solve is determined by the current array.

\subsection{Testing the length of the strip}
Figure~\ref{fig:method} distinguishes interpolation across directions from extension at the requested direction. For even $B=2c<N$, let $X$ now be the converged $B$-bay solution. Construct
\begin{equation}\label{eq:tile}
 Y_j=\begin{cases}
 X_j & j<c,\\
 (X_c+X_{c+1})/2 & c\le j\le N-c+1,\\
 X_{B-N+j} & j>N-c+1.
 \end{cases}
\end{equation}
We average adjacent ring values and check continuity and pad ties. The target solar load is computed at length $N$ and reused across attempts. We recompute thermal irradiation, assemble every target equation and apply Eq.~\eqref{eq:gate}. A sequence of steady load cases can reuse the previous converged strip at the same length as its initial field. Each new direction requires a new load even when the temperature field is reused.

\subsection{Correcting a rejected field}
The doubling control increases $B$ to $\min(2B,N)$ after rejection. The alternative uses the bay residuals already evaluated at $Y$ before summation across sections. On the first rejected strip of the query, we apply Eq.~\eqref{eq:schur} over all $N$ bays, recover the interiors and form
\begin{equation}\label{eq:recover}
 Y^+=Y-\lambda\delta Y,\qquad
 \lambda=\min\left(1,\frac{0.5}{\max_{j,l}|\delta Y_{jl}/Y_{jl}|}\right).
\end{equation}
An identically zero correction uses $\lambda=1$. The cap preserves positive temperatures. We recompute the incoming infrared field at $Y^+$ and repeat both tests. If either fails, we discard the trial and follow the doubling control for the remaining attempts. At $B=N$ we solve the expanded problem directly. A failed nonlinear solve yields no accepted field.

Near axial incidence the tangent can vary strongly between bays. Starting with the first unassigned bay $k$, we assign every remaining bay $j$ with $\max_l|T_{jl}/T_{kl}-1|<0.06$ to its group and repeat until all bays have a representative. We replace $S$ and $L$ by the appropriate group matrices in the section solve and recovery. The 6\% threshold was chosen in a development case. Repeated grouped updates use the smaller of the damping factor and the relative cap in Eq.~\eqref{eq:recover}, with at most 120 residual evaluations. A single recovery step uses the cap alone.

The first attempt pays for the target solar load, a strip solve including its own load, extension and a full check. Let $C_c$ include a correction and recheck and $C_d$ the cost of continuing by doubling from the same rejection. Trying the correction saves $C_d-C_c$ if successful and costs an extra $C_c$ otherwise. Both policies require storage over the entire chain.

\paragraph{Execution rules.}
The starting length and tangent scheme are inputs to the procedure. For the ordinary transfer runs we specify 80 bays and a central tangent. For the near-axial recovery tests we specify 160 bays and grouped tangents from the first iteration. These are experimental settings, with no fitted angular switch. The following rules separate failure of a nonlinear solve from rejection of a converged strip.
\begin{enumerate}
\item Solve at the specified length. Stop and report failure if a temperature becomes nonpositive or the iteration limit is exhausted. At full length, return the converged field.
\item Extend a converged strip and test Eq.~\eqref{eq:gate} on the target. Return a passing field.
\item If correction is enabled and unused, apply Eq.~\eqref{eq:recover} once. Return the corrected field only if both tests pass again.
\item Otherwise double the length up to $N$ and return to step 1. In the trajectory tests each larger strip starts uniformly.
\end{enumerate}
\section{Computational experiments}
\subsection{Reference and case separation}
The full-chain baseline uses CalculiX 2.22 for three-dimensional conduction, nodal ties and nonlinear radiation to 3~K. An external loop supplies absorbed shortwave flux and the current incident infrared contribution as face loads. It begins with zero mutual infrared input, updates the incident field after each solve and passes the resulting temperatures to the next invocation. The original loop stops at $\eta<10^{-5}$ and peak incident infrared change below 0.01~W\,m$^{-2}$. For temperature comparisons we continue to $\eta<10^{-6}$. The common requirement covers global balance only. CalculiX has its own internal convergence criteria and printed output precision. Both implementations share geometry, optical data and the externally evaluated incoming radiation.

\begin{table}[htbp]\centering
\caption{Steady exposures. N and P were reserved before the 80-bay reference runs. G was added to stress visibility outside the interpolation domain.}\label{tab:cases}
\begin{tabular}{crrcl}
\toprule Case & $a$ (deg) & $e$ (deg) & $\alpha$ & Role\\ \midrule
A & 38.25 & $-15.75$ & 0.14 & Familiar scaling direction\\
N & 42.55 & $-19.30$ & 0.14 & Reserved direction\\
O & 58.95 & 34.65 & 0.50 & Damping diagnostic\\
P & 53.45 & 6.20 & 0.14 & Reserved direction\\
G & 0 & 89.45 & 0.50 & Near-axial stress test\\
\bottomrule
\end{tabular}
\end{table}
We compare case A at 2, 5, 10, 20, 40 and 80 bays and add N, O and P at 80 bays. Predictions for both starts were archived before generating the last three reference solutions. Oscillation in O had informed the damping rule, so O serves as a diagnostic. All four ordinary cases were solved with every bay expanded at 10, 20, 40, 80, 160, 320 and 625 bays. We selected $B=80$ retrospectively from extension tests at 10, 40, 80 and 160 bays. An independent optical sample then challenged that choice in A and O.

\subsection{Library acquisition}
We generated three batches of ten-bay solutions. Each batch used one 100-point Latin hypercube over $34^\circ\le a\le64^\circ$ and $-40^\circ\le e\le40^\circ$. Alternating the blanket absorptance by row assigned 50 directions to each value. Stratification applies to the complete batch. We selected the two bandwidths separately for each absorptance by leaving out one complete direction at a time. The candidates were 1, 2, 3, 5, 8 and 12 degrees for each coordinate, with 18 degrees also available for elevation. The selection objective was the root mean squared (RMS) nodal temperature error. The 3,000 bay positions belong to 300 directions.

\begin{table}[htbp]\centering\small
\caption{Cumulative library size and development performance. Wall time and fitting cost are for each new batch and each cumulative fit. The last two columns report mean starting RMS difference and total updates over nine 20-bay development cases using the final damping rule for the updates.}\label{tab:fit}
\begin{tabular}{rrrrrrr}
\toprule Positions&Workers&Wall (s)&Fit (s)&Held out (K)&Start (K)&Updates\\\midrule
1,000&5&176.53&0.395&8.07&8.84&49\\
2,000&8&245.84&0.254&7.34&8.78&52\\
3,000&5&236.79&0.818&6.20&5.50&53\\\bottomrule
\end{tabular}
\end{table}
The replacement rule required a maximum nodal difference below 0.02~K and at least 5\% fewer development updates. Two successive expansions failed to improve the first model. The initial selection gave 48, 52 and 53 updates, and replay with the final damping rule preserved the ranking (Table~\ref{tab:fit}). The deployed bandwidths $(h_a,h_e)$ are $(1,8)$ and $(1,5)$ degrees for the lower and higher absorptances. The full exploration consumed 1,350 CalculiX calls, 659.16~s of parallel acquisition and 1.47~s of fitting. The improvement in initial RMS alone would have favoured the largest library.

\section{Results}
\subsection{What does the reference comparison establish?}
We measure a member temperature by averaging the eight nodal temperatures over all incident solid wall elements of that member, counting an element's nodes once per element. The nine member means exclude blankets, hinges and seats. A two-bay unequal-load check reconstructed opposite section contributions of $+2.21465$ and $-2.21472$~W. The largest remaining bay imbalance was $1.46\times10^{-4}$~W. This check includes conduction through the common section, which an exterior surface sum on one bay would omit.

\begin{table}[htbp]\centering\small
\caption{Comparison at 80 bays. D denotes the CalculiX workflow and E the expanded trained solve. Time uses the original stopping rules. Both balance columns and absolute differences use the common global tolerance after five direct invocations.}\label{tab:direct}
\begin{tabular}{crrrrrr}
\toprule &\multicolumn{2}{c}{Original stops (s)}&\multicolumn{4}{c}{Common global threshold}\\
\cmidrule(lr){2-3}\cmidrule(lr){4-7}
&D&E&$\eta_D$&$\eta_E$&Max node (mK)&Max member (mK)\\\midrule
A&58.92&1.115&$5.82\,10^{-7}$&$2.88\,10^{-8}$&0.270&0.064\\
N&168.85&0.990&$5.74\,10^{-7}$&$2.57\,10^{-8}$&0.290&0.067\\
O&212.53&1.699&$7.28\,10^{-7}$&$1.45\,10^{-9}$&0.641&0.131\\
P&159.16&0.891&$5.01\,10^{-7}$&$6.36\,10^{-7}$&0.537&0.172\\\bottomrule
\end{tabular}
\end{table}
At the common global threshold, all nine comparisons gave nodal differences below 0.642~mK and member differences below 0.173~mK. The corresponding discretization sensitivity was substantially larger. In a separate two-bay A calculation an independent 8,192-ray sample changed a member mean by up to 0.133~K. Joint refinement to 5,832 nodes and 1,872 faces per bay with 2,048 rays per face changed it by 2.267~K. The latter experiment changes conduction and optical discretizations together. Thus Table~\ref{tab:direct} checks agreement on a shared discrete model.

We isolated one component of this sensitivity by bisecting each radial layer while retaining the original 624 exterior faces, optical data and integration on those faces. Both two-bay A calculations used the uniform-start coupled solver. With 3,360 nodes and 2,496 bricks per bay, the largest temperature change at an original node was 0.01523~K. Averaging over the original wall sampling nodes changed member means by at most 0.00164~K. This check leaves circumferential and axial refinement open. The nodal watt criterion is tied to the chosen mesh.

\fig{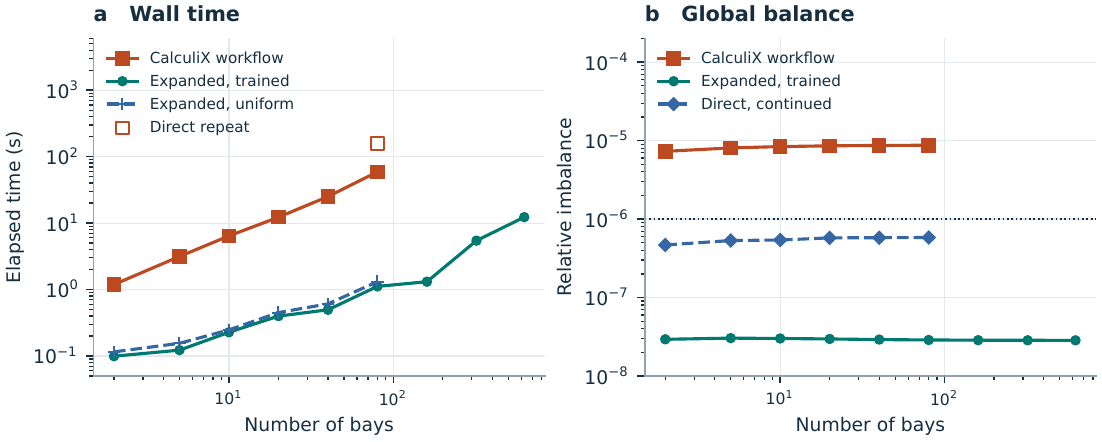}{Measured scaling for A. Direct wall time uses the original four calls, with the open square showing their repeat. Expanded timings are medians of three runs through 80 bays and individual observations above 80. Panel (b) includes the continued direct field and the global acceptance level (dotted). The full-order reference ends at 80 bays.}
The direct timer includes chain construction, load generation, decks, process launches and file access. The expanded timer includes loads, initialization and all updates. Both exclude common optics setup. A one-time local matrix and library load took 0.159~s in the repeat. Solves used single-thread numerical libraries on a shared Intel Core Ultra 9 285H host. The direct observations were single runs, with A measured earlier than N, O and P. Expanded times through 80 bays are medians of three alternating trials per start.

Figure~\ref{fig:cost} illustrates the sensitivity to machine load. Repeating A at 80 bays reproduced the fourth-call printed nodal temperatures exactly, while elapsed time changed from 58.92 to 156.91~s. The fifth call brought that continuous repeat to 193.65~s. Trained solves bracketing it took 1.51 and 1.38~s. Other continuations were timed separately. These observations compare two implementations, including their different use of processes, matrix factorizations and file access. They cannot attribute a fixed speed ratio to a single algorithmic step.

\subsection{What does training buy?}
At 80 bays the uniform expanded solver took 1.312, 1.181, 2.396 and 1.181~s in A, N, O and P. The trained start reduced the respective update counts from 5, 5, 13 and 6 to 4, 4, 10 and 4. Its observed saving was 15.0--29.1\%, averaging 0.344~s per solve. With an equal mixture of these four queries the first acquisition and fit alone would take about 515 queries to recover at this saving. Recovering the entire three-batch exploration would take about 1,920. These estimates exclude development solves and assume stable timing.

The predictor alone performs poorly in the worst regions. In O at 80 bays, the initial RMS difference fell from 37.48 to 13.84~K while the worst initial node difference rose from 117.10 to 124.23~K. Against the expanded trained field at 625 bays, the uncorrected interpolant gave maximum member differences between 1.55 and 30.62~K. The largest contribution to the short online solve time is already present with a uniform start.

For sequential operation we compared a previous-solution start against independent trained starts at seven additional 80-bay directions. For $j=0,\ldots,6$ we used $(a,e)=(39.17+0.62j,-16.36-0.37j)$ degrees and $\alpha=0.14$. None occurs in the deployed library. The history path began uniformly. Each later query reused its own previous field and rebuilt the new solar load. We alternated execution order and used identical corrections. History needed 24 updates and 9.92~s in total, versus 25 and 10.20~s with training. The largest final nodal discrepancy was 0.000883~K. This single smooth sequence provides no evidence of a trained advantage when a recent state is available.

\subsection{What changes over a kilometre?}
Let $t_{ij}(N)$ denote member $j$ in bay $i$ and define
\begin{equation}
 d_i(N)=\max_{1\le j\le9}|t_{ij}(N)-t_{313,j}(625)|,\qquad
 \overline d(N)=N^{-1}\sum_{i=1}^N d_i(N).
\end{equation}
For each end we count inward from one and report the farthest bay on that half exceeding a given threshold. The reference is an empirical central state. In the four ordinary cases the corresponding central member temperatures at 80, 160 and 320 bays differed from their 625-bay counterparts by less than $8\times10^{-8}$~K. This close repetition occurs under the same sampled operator.

\fig{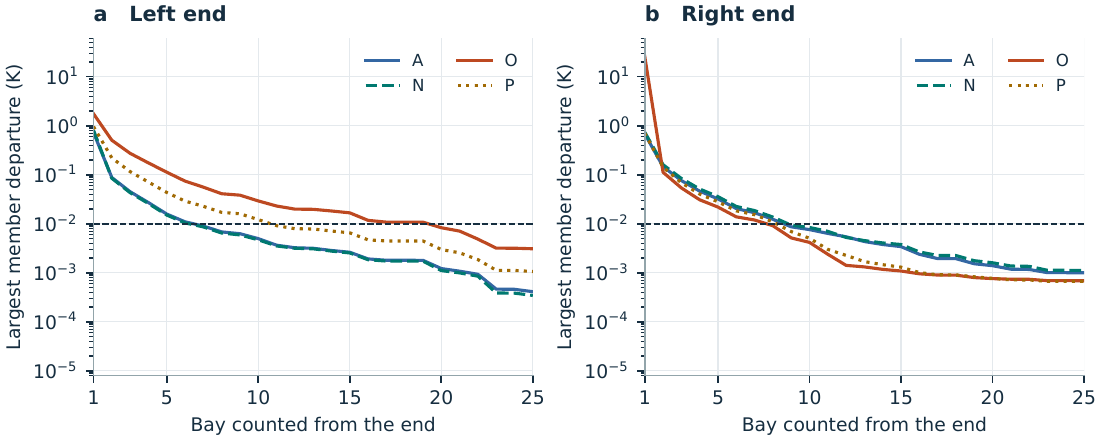}{Departures from the centre of the 625-bay calculation for the first 25 bays from each end. Dashed horizontal lines mark 0.01~K. Values below $10^{-5}$~K are drawn at the plot floor. The sharp right-end peak in O reaches less far than the smaller left-end disturbance.}
\begin{table}[htbp]\centering\small
\caption{End effects in 625 bays. Pairs follow left/right order. The central mean gives equal weight to each of nine members. Distances are bay counts from the relevant end.}\label{tab:end}
\begin{tabular}{crrrr}
\toprule Case&Centre (K)&End values of $d_i$ (K)&Depth at 0.1 K&Depth at 0.01 K\\\midrule
A&196.62&0.724 / 0.681&1 / 2&6 / 8\\
N&196.29&0.809 / 0.736&1 / 2&6 / 8\\
O&230.49&1.751 / 25.752&5 / 2&19 / 7\\
P&194.77&0.960 / 0.700&1 / 2&10 / 8\\\bottomrule
\end{tabular}
\end{table}
Figure~\ref{fig:ends} and Table~\ref{tab:end} separate disturbance amplitude from reach. For O the right-end peak exceeds the left by a factor of nearly 15, yet the left exceeds 0.01~K as far as bay 19. The depths at this threshold remain unchanged at the sampled lengths from 40 through 625 bays. The sum of departures approaches a constant, so its spatial mean decays approximately as $1/N$. O differs from the other cases in both direction and absorptance.

Longitudinal mismatch behaves differently. For chord $c$ let $t_{ic}^{-}$ and $t_{ic}^{+}$ be the two straight-wall means. Define
\begin{equation}
 J_c(N)=0.687\,{\rm m}\sum_i(t_{ic}^{-}+t_{ic}^{+}),\qquad
 M(N)=\max_c J_c(N)-\min_c J_c(N).
\end{equation}
Only 1.374~m of straight composite tube per pitch enters this integral. A common temperature datum cancels. With identical constant axial thermal expansion coefficients, multiplying $M$ by that coefficient gives the difference in unconstrained thermal extensions of the straight portions. A displacement calculation would also require the fittings, joints, supports and structural compatibility.

\fig{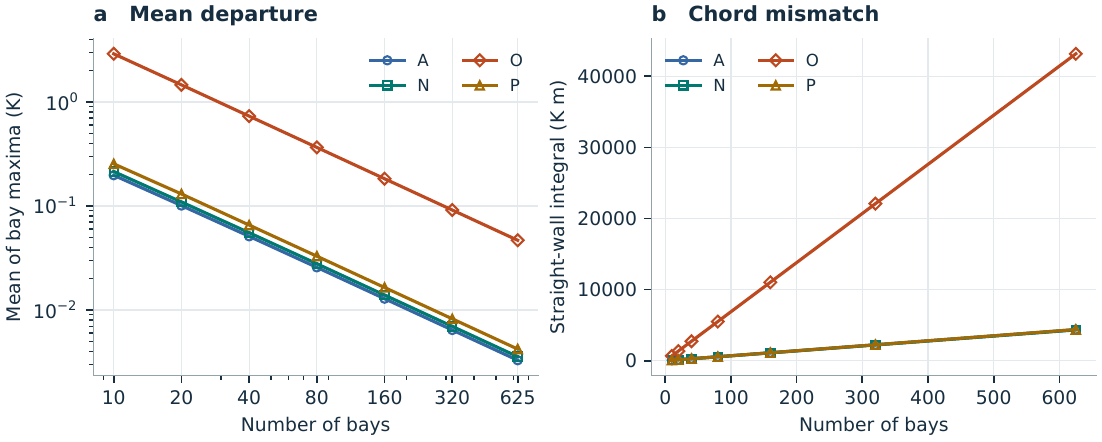}{Spatial dilution and accumulation in the same thermal fields. (a) The mean of the nine-member maxima decays as more interior bays are added. (b) The longitudinal temperature integral continues to grow. A, N and P nearly coincide at this scale.}
Chords 1 and 2 give the maximum and minimum $J_c$ at all 28 sampled lengths and exposures. If their difference per interior bay is $m$ and the two end corrections have a fixed sum $b$, then $M(N)=mN+b$. Fitting only 20 and 40 bays gives the predictions in Table~\ref{tab:mismatch}. The largest absolute difference at 625 bays falls from 0.568~K\,m using 10 and 20 bays to 0.010~K\,m using 20 and 40, and below $1.7\times10^{-6}$~K\,m using 40 and 80. These retrospective checks reuse the same optical sample. Changing that sample shifts $M(625)$ by $-79.1$ and $-128.9$~K\,m in A and O. The near-linear length dependence in Fig.~\ref{fig:growth} coexists with uncertainty in its slope.

\begin{table}[htbp]\centering\small
\caption{Straight-wall mismatch in K\,m. The fitted slope is per bay. The signed discrepancy equals the 20/40 prediction minus the expanded calculation.}\label{tab:mismatch}
\begin{tabular}{crrrrr}
\toprule &Slope&$M(80)$&Predicted $M(625)$&Expanded $M(625)$&Discrepancy\\\midrule
A&7.00791&560.23&4379.534&4379.544&$-0.00984$\\
N&6.92978&553.95&4330.681&4330.690&$-0.00967$\\
O&69.07772&5508.76&43156.119&43156.116&$+0.00313$\\
P&7.01816&560.98&4385.877&4385.884&$-0.00721$\\\bottomrule
\end{tabular}
\end{table}

\subsection{Which extensions pass the full equations?}
Extending ten solved bays gave maximum member differences of 0.0396--0.1111~K. With 40 source bays this range fell to 0.00173--0.00792~K, but all four fields still failed Eq.~\eqref{eq:gate}. Every 80-bay extension passed with the base optics. This result held with uniform as well as trained starts, across three repetitions per case and start. Repetition measures timing variation. There are four distinct exposures.

\begin{table}[htbp]\centering\small
\caption{Paired 625-bay queries without a previous solution. E iterates on all bays and V extends an 80-bay solution. Both use the trained start and preloaded base optics. Savings use E as denominator.}\label{tab:pairs}
\begin{tabular}{clrrr}
\toprule Case&Order&E (s)&V (s)&Saving (\%)\\\midrule
A&E then V&27.88&10.17&63.5\\
A&V then E&27.69&10.09&63.6\\
O&E then V&60.94&12.88&78.9\\
O&V then E&59.44&11.93&79.9\\\bottomrule
\end{tabular}
\end{table}
Table~\ref{tab:pairs} compares the two routes in one session. Both solve for the requested direction. V includes the full check and E stops at the first successful residual evaluation. An additional audit of E lies outside its timer. The maximum nodal discrepancy was below $7\times10^{-7}$~K. Adding 2.008~s to both routes for target setup and 0.256~s to V for strip setup gives savings of 58.4--76.9\% for individual queries. Library acquisition is separate.

\begin{table}[htbp]\centering\small
\caption{Measured online costs in seconds for a 625-bay target. Expanded runs (E) are single observations from the length sweep. Verified extensions (V) are medians of three alternating trials in a later session. U and T denote uniform and trained starts. The final columns give expanded update counts, invariant across the sampled lengths for T.}\label{tab:time}
\begin{tabular}{crrrrrr}
\toprule &E-U&E-T&V-U&V-T&Steps U&Steps T\\\midrule
A&14.89&12.28&8.63&8.46&5&4\\
N&13.55&11.78&9.08&8.75&5&4\\
O&30.23&23.82&10.94&10.02&13&10\\
P&15.22&10.90&8.82&8.00&6&4\\\bottomrule
\end{tabular}
\end{table}
Each V trial solves its own 80-bay strip. The archived expanded result is consulted only after the acceptance decision. Median trained costs across cases ranged from 3.76 to 4.25~s for target solar loading, 1.27 to 2.95~s for the strip solve, and 2.74 to 3.30~s for extension and verification. Individual component medians need not sum to the median total. Reusable 625- and 80-bay optical setup took 3.23 and 0.41~s respectively in the transfer session. The 625-bay setup took 0.72~s in the earlier sweep. Table~\ref{tab:time} thus supports a smaller incremental benefit of training in V, 1.9--9.3\% across the four medians. Cross-session E and V times require greater caution.

\begin{table}[htbp]\centering\small
\caption{Trained extensions evaluated against the expanded 625-bay field. Each column reports the worst absolute value over the four base cases. The last column counts accepted cases using the same numerical threshold for peak imbalance in W and relative balance, at $10^{-6}/10^{-5}/10^{-4}$.}\label{tab:gate}
\begin{tabular}{rrrrrrc}
\toprule $B$ & $r_\infty$ ($\mu$W)&$10^6\eta$&Node (mK)&Member (mK)&$|\Delta M|$ (K\,m)&Pass\\\midrule
10&521.80&257.47&338.45&111.11&1.873&0/0/0\\
40&78.66&9.75&42.95&7.92&0.0892&0/0/4\\
80&0.859&0.631&$<0.001$&$<0.001$&$<10^{-6}$&4/4/4\\
160&0.859&0.632&$<0.001$&$<0.001$&$<10^{-6}$&4/4/4\\\bottomrule
\end{tabular}
\end{table}
Table~\ref{tab:gate} shows how an engineering screening decision could differ from equation closure. If a preliminary study allocates 0.01~K to numerical error in member means, roughly one tenth of the observed two-bay optical sensitivity, every 40-bay candidate meets that illustrative allowance retrospectively. A 0.01~K nodal allowance would reject all four. The tighter balance test maintains a common solver standard when no expanded comparison is available. A hardware tolerance would require a specific antenna error budget.

Across the four 625-bay queries in Table~\ref{tab:time}, the mean difference between uniform and trained median extension times was 0.559~s. At that saving, the acquisition and fitting costs correspond to about 317 queries for the first batch and 1,182 for all three. The earlier estimates of 515 and 1,920 queries apply to the 80-bay expanded solver. Both calculations assume an equal mix of the four cases.

\subsection{Do repeated temperatures imply short-range exchange?}
\fig{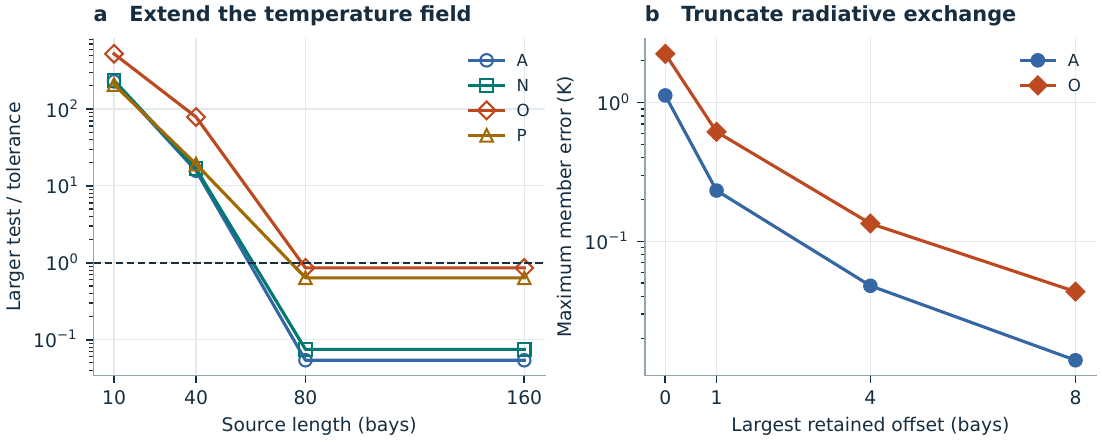}{Two different shortcuts at 625 bays. (a) Maximum of the two residuals normalized by their respective limits after extending a trained strip. Below unity both tests pass. (b) Member differences from the full sampled exchange solution after limiting both reflected sunlight and infrared exchange to the specified separation. Direct visibility remains unchanged.}

The largest observed diffuse offset increased from 34 to 69 bays in the independent sample. The original 80-bay extension retains only 39 bays per end. With the new sample both starts failed at 80 and passed at 160 in both A and O. For A the trained candidate had $\eta=9.71\times10^{-7}$ but $r_\infty=4.31\times10^{-6}$~W. The uniform candidate had $\eta=1.47\times10^{-7}$ but $r_\infty=4.02\times10^{-6}$~W. A global check would accept both. The corresponding trained O peak was $1.81\times10^{-5}$~W. Including the rejected attempt, trained transfer took 19.47 and 26.37~s in A and O, compared with single expanded times of 30.92 and 67.30~s in the same campaign. The accepted trained fields differed from the expanded fields by at most $1.1\times10^{-7}$~K at a node. The new sample itself changed member means by up to 0.134 and 0.207~K. The 0.01~K depths shifted to 6/10 and 13/9.

Figure~\ref{fig:ablation} tests a possible alternative. Removing every inter-bay diffuse block changed member means by up to 1.126~K in A and 2.248~K in O. Keeping eight offsets each way reduced the maxima to 0.0139 and 0.0434~K. O then met $\eta=1.46\times10^{-9}$ in the truncated equations but gave $9.31\times10^{-5}$ in the original equations. Its mismatch difference grew from 0.120~K\,m at 80 bays to 1.136~K\,m at 625. An apparently repetitive interior can still receive appreciable energy from remote members.

\begin{table}[htbp]\centering\small
\caption{Crossed sampling check for the trained A extension to 625 bays. Reach is the largest sampled diffuse offset. Peak and global residuals refer to $B=80$. The final column gives the first passing length under doubling from 80 bays.}\label{tab:rays}
\begin{tabular}{rrrrrr}
\toprule Rays per face & Seed & Reach & $r_\infty$ ($\mu$W)& $10^6\eta$ & Accepted $B$\\\midrule
2,048&43&34&0.054&0.028&80\\
2,048&73&56&17.021&1.855&160\\
2,048&107&29&0.058&0.035&80\\
4,096&43&63&5.050&0.655&160\\
4,096&73&60&8.511&1.222&160\\
4,096&107&42&8.670&0.734&160\\
8,192&43&63&7.445&0.997&160\\
8,192&73&69&4.305&0.971&160\\
8,192&107&91&4.346&0.826&320\\\bottomrule
\end{tabular}
\end{table}
We held the direction and the thermal mesh fixed and varied the diffuse sample in A (Table~\ref{tab:rays}). At 2,048 rays the first passing length was 80 bays in two streams and 160 in the third. At 4,096 rays all three required 160 bays under doubling. At 8,192 rays all three 80-bay candidates passed the global test and failed the nodal test. For seed 107 the longest sampled offset reached 91 bays. Even the 160-bay extension left a peak of 1.478~$\mu$W despite $\eta=9.98\times10^{-8}$. Its 320-bay successor passed. The samples are nested within each seed. Three streams illustrate sensitivity to long paths but provide little information about the tails of the distribution.

\subsection{A near-axial failure and recovery}
Case G directs sunlight nearly along the truss, with its transverse projection parallel to a frame member. The longest observed sunward obstruction spanned 60 bays. The uniform-start 80-bay solve encountered a nonpositive trial temperature. Capping every relative nodal change at 50\% kept temperatures positive, yet a single central tangent still failed in 120 attempts.

We replaced the central tangent with the grouped tangents described above, keeping the same relative cap and residual.

\fig{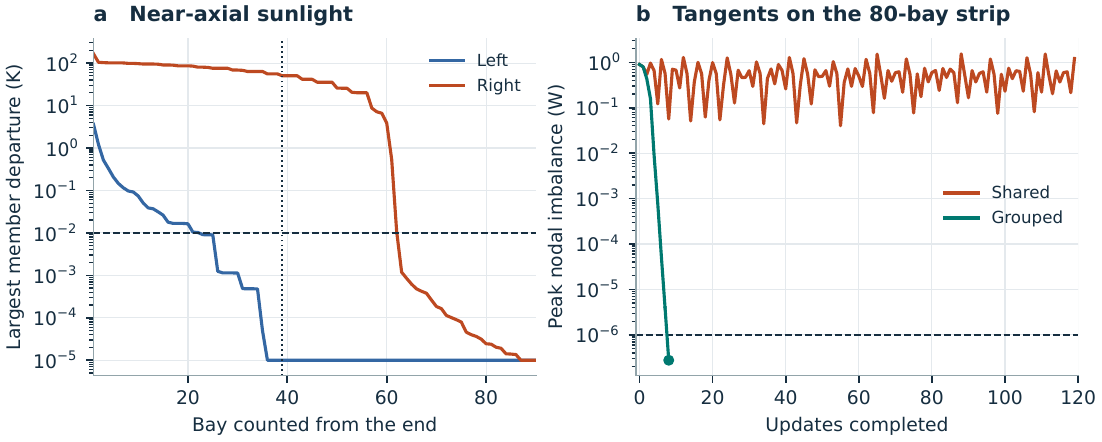}{Case G with the base optical sample. (a) The vertical dotted line marks the 39 retained bays of an 80-bay extension. The horizontal line marks 0.01~K. (b) Pre-update peaks with a positive-temperature step cap. The grouped method passed after eight updates. The single tangent failed to settle.}
The grouped solver needed eight updates at 80, 160 and 625 bays, with 30 representatives on the last expanded update. The 0.01~K reach was 22 bays on the left and 62 on the right (Fig.~\ref{fig:grazing}). The 80-bay extension left $\eta=0.249$ and a peak of 0.421~W. The 160-bay extension gave $\eta=6.35\times10^{-7}$ and $r_\infty=3.87\times10^{-7}$~W. Its maximum member difference from the grouped expanded solve was 0.000108~K. The two-attempt path took 45.58~s and the expanded calculation 66.47~s in a single diagnostic run. This stress case motivated the modification and cannot establish its performance across grazing angles.

We then refined direct visibility from $2\times2$ to $4\times4$ Gauss points per face while retaining the original diffuse operator and thermal quadrature. We first reproduced the original absorbed solar load with the two-point rule per axis. Table~\ref{tab:shadow} gives results for three nearby directions. At $89.45^\circ$ the largest change in member mean between the accepted refined extension and the original expanded solution was 8.67~K. The right-end depth remained 62 bays. The 160-bay candidate at $89.55^\circ$ failed with $r_\infty=2.19\times10^{-6}$~W and $\eta=2.55\times10^{-6}$, prompting a 320-bay calculation. These sensitivity tests retain a collimated beam. Finite solar angular extent and finer shadow integration could alter the profile.

\begin{table}[htbp]\centering\small
\caption{Near-axial tests with 16 direct visibility points per face. Each strip took eight grouped updates. Depths at 0.01~K use the accepted extension's own centre. The source sequence starts at 160 bays.}\label{tab:shadow}
\begin{tabular}{rrrrrr}
\toprule $e$ (deg)&Farthest beam hit&Accepted $B$&Depths&$r_\infty$ ($\mu$W)&$10^6\eta$\\\midrule
89.35&51&160&25 / 52&0.213&0.617\\
89.45&61&160&25 / 62&0.426&0.622\\
89.55&74&320&22 / 75&0.186&0.506\\\bottomrule
\end{tabular}
\end{table}

\subsection{When does one correction replace a longer solve?}
At $89.55^\circ$ we solved the expanded 625-bay problem from a uniform temperature. Three additional updates brought the peak below $10^{-10}$~W and the relative imbalance below $10^{-10}$. Table~\ref{tab:tight} uses this tighter field as the reference. Doubling improved both balance measures and reduced the absolute mismatch discrepancy, yet increased the maximum member discrepancy. The single correction in Eq.~\eqref{eq:recover} reduced the latter from 0.830 to 0.0164~mK.

\begin{table}[htbp]\centering\small
\caption{Differences from the tighter expanded calculation at $89.55^\circ$. The original stopping tests apply to every row. Member denotes the largest absolute difference over all nine members in every bay.}\label{tab:tight}
\begin{tabular}{lrrrr}
\toprule Field&$r_\infty$ ($\mu$W)&$10^6\eta$&Member (mK)&$\Delta M$ (K\,m)\\\midrule
Expanded&0.193&0.524&0.747&$-0.02987$\\
160 extended&2.194&2.550&0.830&$-0.06069$\\
320 extended&0.186&0.506&0.992&$-0.03017$\\
160 corrected&0.0647&0.131&0.0164&$-0.00150$\\\bottomrule
\end{tabular}
\end{table}

We compared three responses to rejection. Tightening both strip tolerances to $10^{-10}$ in their respective units and extending again recovered only the $89.50^\circ$ field. One full correction recovered that field and the $89.55^\circ$ field. Doubling recovered all three (Table~\ref{tab:retry}). At $89.60^\circ$ the peak fell from 0.135~W to 126~$\mu$W after one correction, still well above the limit. The longest sampled obstruction exceeded the 79 bays retained at either end. This coincidence suggests a diagnostic to test across other directions.

\begin{table}[htbp]\centering\small
\caption{Three rejected 160-bay extensions with $4\times4$ beam quadrature. Common time covers loading, solving and checking the initial strip with preloaded 160- and 625-bay optics. The next two columns are separate additional times including rechecks. Doubling includes new 320-bay optics.}\label{tab:retry}
\begin{tabular}{rrrrrl}
\toprule $e$ (deg)&Beam reach&Common (s)&Correct (s)&Double (s)&Correction\\\midrule
89.50&67&12.57&3.72&18.29&Pass\\
89.55&74&11.71&3.66&20.43&Pass\\
89.60&84&13.43&3.71&18.57&Fail\\\bottomrule
\end{tabular}
\end{table}

\subsection{Continuing a previous steady solution}
In a development sequence starting at $89.35^\circ$, the full-array solver reused the last accepted temperature at $89.351^\circ$, $89.45^\circ$ and $89.55^\circ$ in turn. It took 13.22, 34.15 and 34.58~s. Starting each strip uniformly at 80 bays and doubling on rejection took 18.63, 20.20 and 37.22~s. The strip route saved 7.2\% in aggregate despite taking longer on two steps.

For a second trajectory we fixed three new elevations before running the comparison. Both strip policies now retained their own last converged 160-bay field, even when its extension failed. The full route retained its own 625-bay field. All started from the corresponding solutions at $89.35^\circ$. Each route rebuilt its solar loads and used grouped tangents, the base diffuse sample and $4\times4$ beam quadrature. Larger strips started uniformly. We reversed the execution order for a second replay.
\begin{table}[htbp]\centering\small
\caption{New near-axial trajectory. H continues the full field. D doubles the strip on rejection. C tries one correction before doubling. Each pair gives seconds in the first and second replay. The last column gives the accepted path for C.}\label{tab:trajectory}
\begin{tabular}{rrrrl}
\toprule $e$ (deg)&H&D&C&C outcome\\\midrule
89.354&15.72 / 16.91&7.78 / 7.84&8.12 / 7.53&160 accepted\\
89.535&30.41 / 31.45&30.17 / 32.01&16.30 / 16.94&160 corrected\\
89.615&29.65 / 31.15&30.93 / 34.52&33.65 / 34.22&320 after retry\\
\midrule Total&75.78 / 79.51&68.87 / 74.36&58.07 / 58.70&\\\bottomrule
\end{tabular}
\end{table}
Table~\ref{tab:trajectory} includes new loads, checks, rejected attempts and larger model setup. The previous state and initial optical setup (0.71~s for 625 bays and 0.18~s for 160 bays) are outside the timers. H, D and C ran in that order at each step of the first replay and in reverse order in the second. H used 4, 8 and 7 full updates. Both strip methods used 4, 8 and 7 updates at 160 bays. D added eight 320-bay updates on each of the last two steps. C tried one full update on each of those steps and required eight 320-bay updates only on the last.

Relative to H, C saved 23.4\% and 26.2\% across the three steps. The maximum absolute member difference from H was 0.434~mK. Both strip routes reached the same 320-bay result on the last step, where H was fastest. These two replays ran separately from the optical experiments on a shared host. In two earlier replays that overlapped other calculations, H took 205.06 and 145.95~s, D took 178.35 and 123.43~s, and C took 130.78 and 92.57~s. The repeated measurements describe one trajectory.

\subsection{What changes when the source has angular extent?}
We replaced the single beam at $89.55^\circ$ by a uniform radiance disk of assumed angular radius $\beta=0.266^\circ$. The projected disk is divided into $n$ equal-area annuli with $4n$ azimuthal sectors each. At radial index $j=0,\ldots,n-1$ we use $\sin^2\theta_j=(j+1/2)\sin^2\beta/n$ and sector midpoints. For the resulting $L=4n^2$ directions $d_l$ the direct input is
\begin{equation}
 s_f=\frac{1361}{L}\sum_{l=1}^{L}
 \frac{v_f(d_l)\max(0,n_f\cdot d_l)}{d\cdot d_l}.
\end{equation}
The denominator converts projected area to solid angle and preserves 1361~W\,m$^{-2}$ on an unobstructed plane normal to $d$. We combine the incident powers before scattering and solving for temperature. For the first five rows of Table~\ref{tab:disk} we iterated on all 625 bays from the 160-bay extension. The four disk cases took four full updates each and the beam case took one. The last two rows use uniform starts on all 625 bays.

\fig{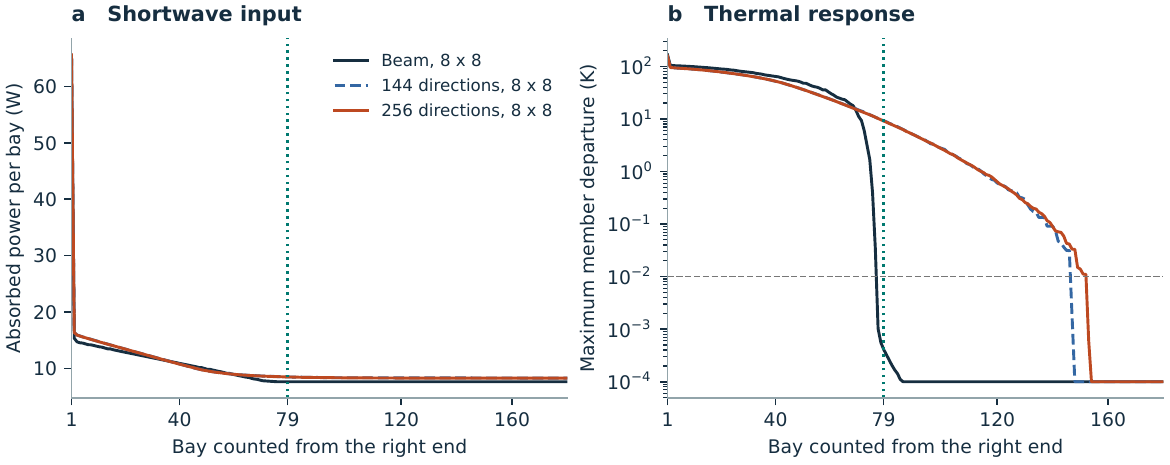}{Near-axial illumination at fixed central direction and $8\times8$ face quadrature. The dotted line marks the 79 retained bays. Departures refer to each field's own centre, with a floor of $10^{-4}$~K and a dashed threshold of 0.01~K.}

\begin{table}[htbp]\centering\small
\caption{Optical sensitivity at fixed thermal mesh. $q$ counts visibility points per face axis. Depth is the right-end reach at 0.01~K. The last column gives the largest absolute member difference from the preceding row.}\label{tab:disk}
\begin{tabular}{rrrrrr}
\toprule $q$&Directions&Absorbed (W)&Beam reach&Depth&Max change (K)\\\midrule
4&1&4981.74&74&75&\\
4&16&5419.10&111&111&37.451\\
4&64&5389.11&136&135&3.132\\
8&64&5545.65&136&136&1.563\\
8&144&5457.47&147&146&0.985\\
8&256&5451.12&152&152&0.305\\
8&1&5076.21&75&76&39.628\\\bottomrule
\end{tabular}
\end{table}
At $4\times4$ face quadrature the 64-direction disk extended the right-end disturbance from 75 to 135 bays. With $8\times8$ face integration the maximum member change from 64 to 144 directions was 0.985~K (Table~\ref{tab:disk}). In the 144-direction test the 160-bay extension differed from the iterated target by up to 8.55~K in member means. One correction reduced this to 0.789~K and failed both tests. Extending 320 bays passed with a discrepancy of 0.088~mK.

At $8\times8$ face quadrature the right-end depth rose from 76 bays for a single beam to 152 bays for the 256-direction disk (Fig.~\ref{fig:disk}). Total absorbed power increased from 5076.21 to 5451.12~W and the largest member difference was 39.63~K. Refining the disk from 144 to 256 directions changed a member mean by up to 0.305~K and the depth by six bays. These are sensitivity results at finite resolution.

At 256 directions the 160-bay extension left a peak of 0.0220~W. One correction left 936~$\mu$W. The 320-bay extension passed with a peak of 0.500~$\mu$W and $\eta=1.54\times10^{-7}$. Its maximum member difference from the expanded solution was 0.0206~mK. The target load took 3.53~s. The 160-bay attempt with correction and the 320-bay solve added 14.97 and 19.09~s, respectively, including strip setup and checks. Summing unrounded times gives 37.59~s with fallback and 22.62~s for a 320-bay start, against 28.66~s for full iteration including loading. These single-run totals exclude common target setup, diagnostic comparisons and file output. The faster starting length is known retrospectively.

\paragraph{Implementation checks.}
For a rectangular screen at unit distance we compared disk visibility with an area integral. For projected radius $s=\sin\beta$ and screen covering $x\ge h$ at $z=1$, the projected boundary is $x=h\sqrt{(1-y^2)/(1+h^2)}$. We integrated the visible width clipped to the disk for $h=0,\pm s/2$. All sampled ray classifications matched the analytic boundary. The largest absolute visible fraction error was 0.000191 or less at 256 directions. On the truss, pointwise visibility on 12 bays agreed with the offset accumulation at 144 directions within $3\times10^{-11}$~W\,m$^{-2}$. A separate global assembly using shared node indices confirmed both residual tests on nine trajectory and five optical fields. These checks share the geometry and radiation routines.

\section{Discussion}
For an isolated query, the main saving comes from avoiding repeated radiation updates on the full span. Training reduces the cost of the strip solve but leaves target loading and verification intact. For a sequence, the previous field is available at either scale. The decision after a failed check then depends on how much of the array the strip has misrepresented. A single correction can be economical when the field is already close to balance. If a long shadow extends well into the repeated interior, the same correction can add cost before doubling.

Two spatial scales enter this decision. A threshold on member temperatures measures a physical response within the assumed model. The residual test is also sensitive to small localized changes in surface exchange and to the seam between the retained and repeated parts. For O a 40-bay source preserves 19 bays at each end, as many as the larger measured 0.01~K depth. Its extension still fails. The longest sampled offset is likewise a property of a finite ray set. Multiple reflections and conduction can propagate influence beyond one such offset.

The steady, perfectly connected chain permits a controlled study of length. Hardware assessments would need measured anisotropic properties, hinge conductance, blanket behaviour and independent verification of the illumination model. Mesh refinement and optical sampling deserve separate convergence studies. The present timing comparison includes implementation choices and shared-host variability. Above 80 bays the evidence consists of assembled residuals and comparisons against expanded solutions of the same equations. Additional independent reference calculations would be needed for long-span validation.

\section{Conclusions}
The repeated interior of a kilometre-long antenna truss allowed a short nonlinear solve to supply a candidate for every bay. Retaining both physical ends and checking the complete radiative exchange preserved a test of finite-array equilibrium. In four ordinary exposures the centre stabilized with length while the longitudinal temperature integral continued to grow.

The full check also supplied a useful correction. Under collimated illumination it recovered two rejected near-axial candidates in less than four additional seconds each. A third failed again and passed after doubling. The trajectory with previous solutions exercised direct acceptance, recovery and fallback. Correction with fallback saved time over the complete trajectory, while continuing the full field was faster on the final step. Training supplied only a small additional saving for isolated verified extensions.

Changing the diffuse sample moved the first passing length in one ordinary exposure from 80 to as many as 320 bays under doubling. For a finite disk, trying 160 bays and then doubling cost more than full iteration in the 256-direction test. Estimating the initial length from the target illumination before solving the strip is therefore a practical question for future tests.

\section*{Data and implementation}
The accompanying research materials contain the exposure definitions, geometry generator, solver routines, tabulated comparisons, figure sources and recorded trials. The thermal mismatch is reported in temperature times length. No mechanical displacement or hardware temperature measurements enter the study.
\FloatBarrier
\appendix
\section{Where the 40-bay candidates fail}
Table~\ref{tab:peaks} locates the worst assembled node after extension. With 19 bays retained per end, all four maxima occur inside the replicated region. The peak can lie some distance from the transition between the retained and repeated bays. A check restricted to the two transitions would therefore miss the largest imbalance.
\begin{table}[htbp]\centering\small
\caption{Base sample, $B=40$, $N=625$. The peak bay uses one-based indexing from the left. $L_1=\|R\|_1/P_s$. Temperature columns are maximum absolute discrepancies and the mismatch difference is signed.}\label{tab:peaks}
\begin{tabular}{crrrrrr}
\toprule &Peak bay&Peak ($\mu$W)&$10^6 L_1$&Node (mK)&Member (mK)&$\Delta M$ (K\,m)\\\midrule
A&40&15.72&7.69&12.35&1.73&$-0.01646$\\
N&587&16.74&8.05&15.25&1.83&$-0.01332$\\
O&35&78.66&10.10&42.95&7.92&$+0.08918$\\
P&35&19.19&7.01&13.28&3.10&$+0.00784$\\\bottomrule
\end{tabular}
\end{table}
\FloatBarrier

\bibliographystyle{elsarticle-num}
\bibliography{references}
\end{document}